\documentclass[linenumber]{aastex631}

\shortauthors{Deng et al.}
\graphicspath{{./}{figures/}}
\usepackage{amsmath}
\usepackage{longtable}
\usepackage{graphicx}
\usepackage{xcolor}
\usepackage{bm}
\makeatletter

\newcommand{\Rmnum}[1]{\expandafter\@slowromancap\romannumeral #1@}
\makeatother
\begin{document}
\title{GRB~110213A: Connecting Prompt Pulses and Chromatic Afterglow Evolution through the Two-Jet Model}
\correspondingauthor{Yong-Feng Huang; Chen Deng; Jin-Jun Geng}
\email{hyf@nju.edu.cn; dengchen@nju.edu.cn; jjgeng@pmo.ac.cn}

\author[0000-0002-2191-7286]{Chen Deng}
\affiliation{School of Astronomy and Space Science, Nanjing
University, Nanjing 210023, China}
\affiliation{Key Laboratory of Modern Astronomy and Astrophysics
(Nanjing University), Ministry of Education, Nanjing 210023, China}

\author[0000-0001-7199-2906]{Yong-Feng Huang}
\affiliation{School of Astronomy and Space Science, Nanjing
University, Nanjing 210023, China}
\affiliation{Key Laboratory of Modern Astronomy and Astrophysics
(Nanjing University), Ministry of Education, Nanjing 210023, China}

\author[0000-0001-9648-7295]{Jin-Jun Geng}
\affiliation{Purple Mountain Observatory, Chinese Academy of Sciences,
Nanjing 210023, China}

\author[0000-0002-6189-8307]{Ze-Cheng Zou}
\affiliation{Center for Astrophysics, Guangzhou University, Guangzhou 510006, China}

\author[0000-0001-7943-4685]{Fan Xu}
\affiliation{Institute of Space Weather, Nanjing University of Information 
Science and Technology, Nanjing, China}

\author[0009-0000-0467-0050]{Xiao-Fei Dong}
\affiliation{School of Astronomy and Space Science, Nanjing
University, Nanjing 210023, China}

\author[0009-0002-8460-1649]{Chen Du}
\affiliation{School of Astronomy and Space Science, Nanjing
University, Nanjing 210023, China}

\author[0000-0002-5238-8997]{Chen-Ran Hu}
\affiliation{School of Astronomy and Space Science, Nanjing
University, Nanjing 210023, China}

\begin{abstract}
Multiple discrete pulses in the prompt phase of gamma-ray bursts (GRBs) may 
reflect successive relativistic outflows launched by the central engine. 
GRB~110213A exhibits two prompt pulses and a chromatic afterglow, with two 
optical bumps bracketing a single broad X-ray peak. The difficulty of 
explaining this behavior within a single forward-shock framework motivates 
us to explore whether the two pulses are linked to distinct afterglow 
components. Pulse-resolved spectral analysis shows that the first pulse has 
a higher spectral peak energy than the second, although its isotropic-equivalent 
gamma-ray energy is only approximately one-seventh that of the latter. We 
first examine a shell-interaction scenario, in which the peak time and peak 
flux ratios of the two optical bumps imply a collision time of 
$>10^3$ s, too late to account for the early X-ray rise. We therefore model 
the multi-wavelength afterglow as the superposition of two approximately 
independent forward shocks. A faster, narrower first jet is associated 
with the initial optical bump, while a slower, wider second jet dominates the 
later rebrightening. Their combined emission produces the smooth X-ray peak. 
Under the proposed pulse--jet association and adopted jet geometry, 
the inferred prompt radiative efficiencies are $\sim1.1\%$
and $\sim28.2\%$ for the first and second jets, respectively, suggesting different
internal dissipation conditions in the two outflows. Our results highlight the 
importance of combining prompt emission and multi-wavelength afterglow to 
investigate the connection between GRB jet properties and the activity of 
the central engine.
\end{abstract}

\keywords{Gamma-ray bursts (629); Non-thermal radiation sources (1119); Relativistic jets (1390)}

\section{Introduction}
Gamma-ray bursts (GRBs) are among the most luminous electromagnetic transients in 
the universe and are generally attributed to ultra-relativistic outflows powered by 
compact central engines \citep{Piran:2004RvMP...76.1143P,Meszaros:2006RPPh...69.2259M,
Kumar:2015PhR...561....1K,Zhang:2018pgrb.book.....Z}. In the standard fireball 
framework, the prompt emission is commonly interpreted as arising from dissipation within the 
relativistic outflow, for example through internal shocks \citep{Rees:1994ApJ...430L..93R} 
or magnetic reconnection \citep{Zhang:2011ApJ...726...90Z}. As the outflow interacts 
with the circumburst medium, it drives an external shock that accelerates electrons 
and produces long-lived nonthermal afterglow emission \citep{Meszaros:1997ApJ...476..232M,
Sari:1998ApJ...497L..17S,Gao:2013NewAR..57..141G,Fraija:2025MNRAS.543.2686F}. In the 
simplest description, the afterglow originates from a single forward-shock emission 
region whose dynamics can be described by the Blandford--McKee (BM) self-similar 
solution \citep{Blandford:1976PhFl...19.1130B}. However, observations in the \textit{Swift} 
era have shown that a substantial fraction of GRBs exhibit X-ray plateaus, flares, and 
rebrightening episodes that are not expected in the simplest external shock 
scenario \citep{Burrows:2005Sci...309.1833B,Nousek:2006ApJ...642..389N,
Zhang:2006ApJ...642..354Z,Li:2021ApJ...922...22L,Ren:2026ApJ...997L..33R}.

The X-ray plateau is one of the most extensively studied deviations from
the simplest picture, although its physical origin remains
debated \citep{Dereli-Begue:2022NatCo..13.5611D,Pe'er:2024Galax..13....2P,
Li:2026ApJ...998..298L}. One natural explanation invokes continuous energy 
injection into the external shock \citep{Dai:1998A&A...333L..87D,Zhang:2001ApJ...552L..35Z}. 
For example, the spin-down of a newborn millisecond magnetar can
continuously supply energy to the blast wave and produce a plateau-like
afterglow evolution \citep{Dall'Osso:2011A&A...526A.121D,
Rowlinson:2013MNRAS.430.1061R,Lu:2014ApJ...785...74L,Stratta:2018ApJ...869..155S,
Sarin:2020MNRAS.499.5986S,Deng:2026ApJ..1000...97D,Dong:2026arXiv260723114D,Fraija:2026MNRAS.550g1295F}. Several 
empirical correlations (e.g., the Dainotti relation and the L-T-E correlation) associated 
with X-ray plateaus have been identified through statistical studies of large GRB 
samples, and they are broadly consistent with an energy-injection interpretation 
\citep{Dainotti:2008MNRAS.391L..79D,Dainotti:2010ApJ...722L.215D,Xu:2012A&A...538A.134X,
Dainotti:2016ApJ...825L..20D,Tang:2019ApJS..245....1T,Xu:2021ApJ...920..135X,
Deng:2023ApJ...943..126D,Lenart:2025JHEAp..4700384L}. However, in a single-zone 
energy-injection scenario, the injected energy primarily modifies the dynamics 
of the external shock and is expected to produce approximately synchronized 
multi-wavelength evolution \citep{Zhang:2002ApJ...566..712Z,Liang:2026ApJ..1006..102L}. Some GRBs instead 
exhibit chromatic evolution, with different bands showing distinct temporal breaks
\citep{Liang:2007ApJ...670..565L,Panaitescu:2011MNRAS.414.3537P}. Such behavior has 
motivated models with multiple emission regions, including two-component jets 
\citep{Huang:2004ApJ...605..300H,Oates:2007MNRAS.380..270O,dePasquale:2009MNRAS.392..153D,
Zhu:2024MNRAS.527.1638Z}, long-lived reverse-shock emission \citep{Genet:2007MNRAS.381..732G,
Uhm:2012ApJ...761..147U,Geng:2016ApJ...825..107G}, and high-latitude radiation of 
structured jets \citep{Ascenzi:2020A&A...641A..61A,Oganesyan:2020ApJ...893...88O,
Panaitescu:2025ApJ...989...33P}.

Some GRBs contain multiple prompt-emission episodes separated by quiescent intervals 
\citep{Charisi:2015MNRAS.448.2624C,Li:2026ApJS..283...47L}. Their temporal structure 
may trace the activity history of the central engine \citep{Ramirez-Ruiz:2001MNRAS.320L..25R} 
and help constrain the subsequent dynamics of multiple shocks \citep{Geng:2025ApJ...984L..65G}. 
For GRB~240529A, \cite{Sun:2024ApJ...976L..20S} reported two energetic prompt episodes 
separated by a quiescent interval of approximately 400 s and interpreted the X-ray 
plateau and optical rebrightening as signatures of two shocks launched independently 
by the central engine. For GRB~060729, \citet{Geng:2025ApJ...984L..65G} jointly 
analyzed the prompt pulses, X-ray flares, and broadband afterglow and modeled the 
emission with three jet components whose successive interactions shaped the 
afterglow. These studies suggest that prompt-emission timing and multiwavelength 
afterglow observations can be analyzed together to constrain jet dynamics in 
complex GRBs.

GRB~110213A exhibits two main prompt pulses in the 50--300 keV band 
\citep{Foley:2011GCN.11727....1F} with two prominent bumps in its optical afterglow 
\citep{Cucchiara:2011ApJ...743..154C}. The X-ray light curve evolves more smoothly, 
showing a broad peak followed by a normal decay rather than the double-peaked 
morphology seen in the optical band. This chromatic evolution is difficult to 
explain in a single forward-shock scenario with energy injection. 
\cite{Wang:2022ApJ...939...39W} interpreted the early optical/X-ray differences 
using a cascade-radiation model that includes synchrotron and synchrotron 
self-Compton (SSC) emission. \cite{Kusafuka:2025MNRAS.544.3115K} proposed 
a magnetized thick-shell model incorporating both reverse-shock and 
forward-shock emission to account for the chromatic afterglow evolution of 
GRB~110213A. These studies indicate that the early afterglow of GRB~110213A 
requires models beyond a single-zone forward-shock component. The possible 
association between the two prompt pulses and distinct afterglow components, 
however, has not been examined within a unified prompt--afterglow analysis.

In this work, we test whether two ejecta components, potentially associated with 
the two prompt pulses, can account for the complex multi-wavelength afterglow of 
GRB~110213A. The remainder of this paper is organized as follows. 
In Section~\ref{sec2}, we present the pulse-resolved spectral analysis of the 
prompt phase and compile the multi-wavelength afterglow observations of GRB~110213A. 
In Section~\ref{sec3}, we examine a shell-interaction scenario and then model 
the afterglow as the superposition of two approximately independent external 
shocks. In Section~\ref{sec4}, we discuss the proposed prompt--afterglow 
association and the possible physical origin of the two jet components. We 
summarize our main conclusions in Section~\ref{sec5}. Throughout this paper, 
we adopt a spatially flat $\Lambda$CDM cosmology with $H_0=67.4~{\rm km~s^{-1}~Mpc^{-1}}$ 
and $\Omega_{\rm m}=0.315$ \citep{PlanckCollaboration:2020A&A...641A...6P}.

\section{Observations of GRB~110213A}
\label{sec2}
\subsection{Prompt phase}
The Gamma-ray Burst Monitor (GBM) onboard the Fermi satellite triggered on GRB~110213A 
at 05:17:11.27 UT on 2011 February 13 (hereafter $T_0$; \citealt{Foley:2011GCN.11727....1F}). 
The burst was also detected by Konus-Wind and \textit{Swift} approximately 17~s later 
\citep{D'Elia:2011GCN.11705....1D,Golenetskii:2011GCN.11723....1G}. The refined 
\textit{Swift}/BAT ground position is R.A. = $42.978^\circ$, decl. = $+49.278^\circ$ (J2000), 
with an uncertainty of 1.4 arcmin \citep{Barthelmy:2011GCN.11714....1B}. The GBM light 
curve consists of two main pulses and has a duration of $T_{90}\simeq33$ s in the 
50--300 keV band \citep{Foley:2011GCN.11727....1F}. This two-pulse structure motivates 
the pulse-resolved spectral analysis presented below.

\begin{figure}[ht!]
\gridline{\fig{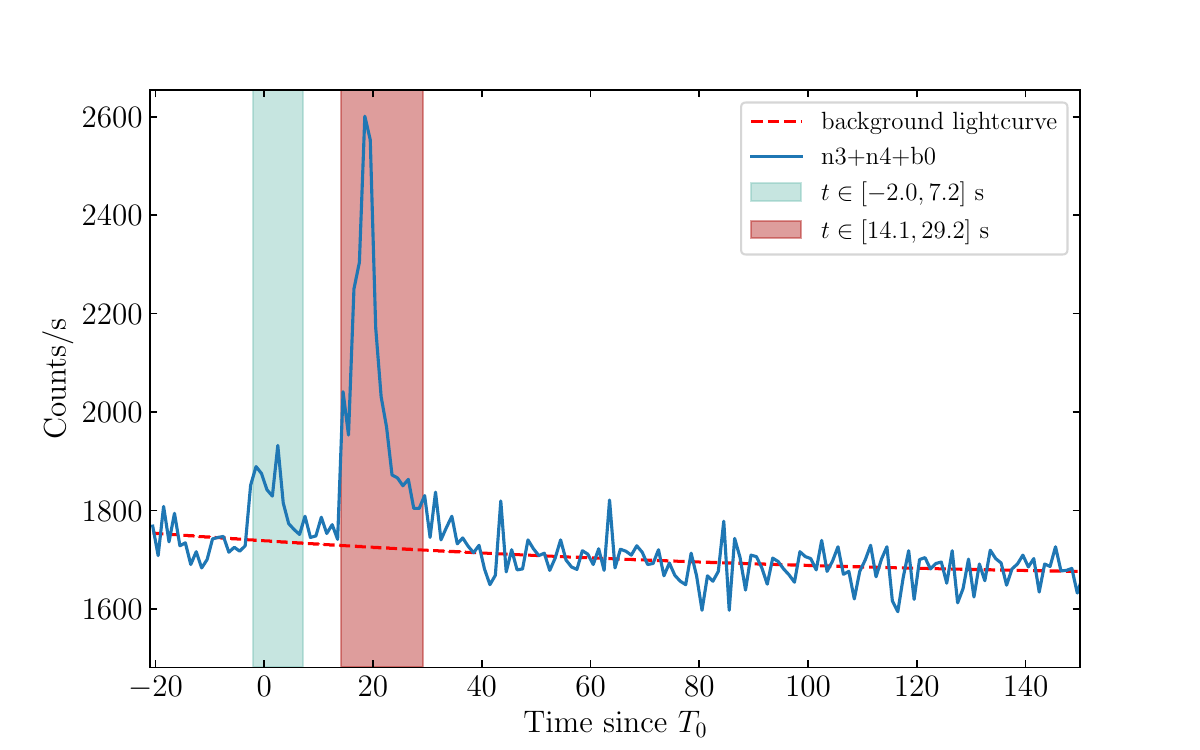}{1\textwidth}{}} 
\caption{Prompt-emission light curve of GRB~110213A observed by Fermi/GBM 
in the 50--500 keV energy band. The solid curve shows the count-rate light 
curve obtained by combining three GBM detectors (n3, n4, and b0), while the dashed 
curve represents the fitted background. The shaded regions 
indicate the time intervals $t\in [-2.0,7.2]$ s and $t\in [14.1,29.2]$ s 
adopted for the spectral analysis of Pulse I and Pulse II, respectively.}
\label{fig1}
\end{figure}

Using the \textit{Swift}/BAT localization of GRB~110213A, we selected the GBM detectors 
with the smallest viewing angles to the source, namely the two NaI detectors n3 and n4, 
and the BGO detector b0. The time-tagged event data were retrieved and extracted 
using the Python package \texttt{heapy} \citep{heapy}. The background was 
estimated iteratively by excluding intervals with emission exceeding an initial 
smooth baseline at a significance above $3\sigma$. Within the $[-20,200]$~s extraction 
window, the intervals retained for background fitting were $[-20,-2.4]$, $[9.7,14.1]$, 
and $[33.9,200]$~s for n3; $[-20,-3.5]$ and $[39.4,200]$~s for n4; and $[-20,15.2]$ 
and $[24.0,200]$~s for b0. The background count rate in each energy channel was fitted 
with a second- or third-order polynomial, with the degree automatically determined by 
the number of retained background time bins. Figure~\ref{fig1} shows 
the resulting GBM prompt light curve in the 50--500 keV band. The light curve exhibits 
two well-separated pulses. We refer to the first and second pulses as Pulse~I and 
Pulse~II, respectively. For the pulse-resolved spectral analysis, we adopted the time 
intervals $[-2.0,7.2]$ s and $[14.1,29.2]$ s relative to $T_0$, respectively, as 
indicated by the two shaded regions. For each detector and pulse interval, a 
detector response matrix was generated using \texttt{gbm\_drm\_gen}
\citep{Burgess:2018MNRAS.476.1427B,Berlato:2019ApJ...873...60B}
with the observing geometry at the interval midpoint.

\begin{figure}[ht!]
\centering
\gridline{
  \fig{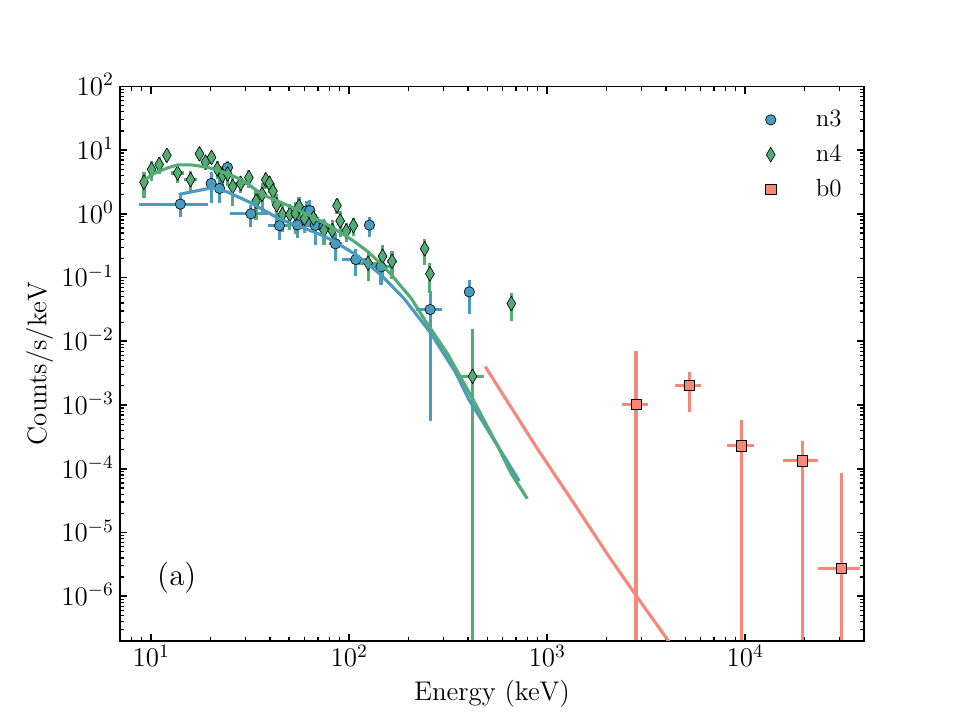}{0.5\textwidth}{}\hspace{-0.5cm}
  \fig{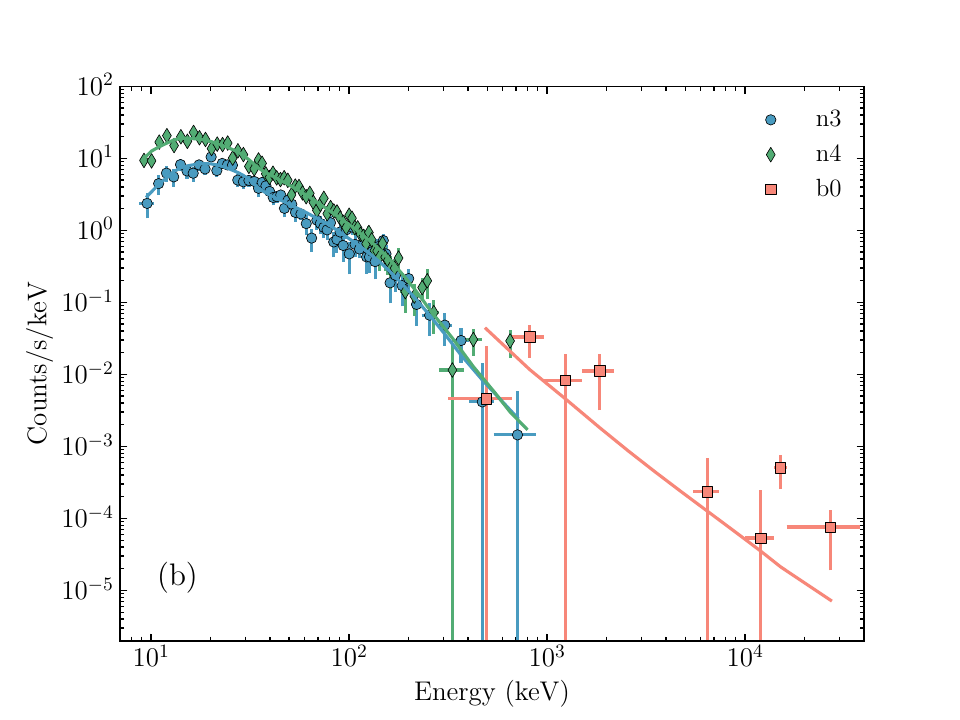}{0.5\textwidth}{}
}
\vspace{-1cm}
\gridline{
  \fig{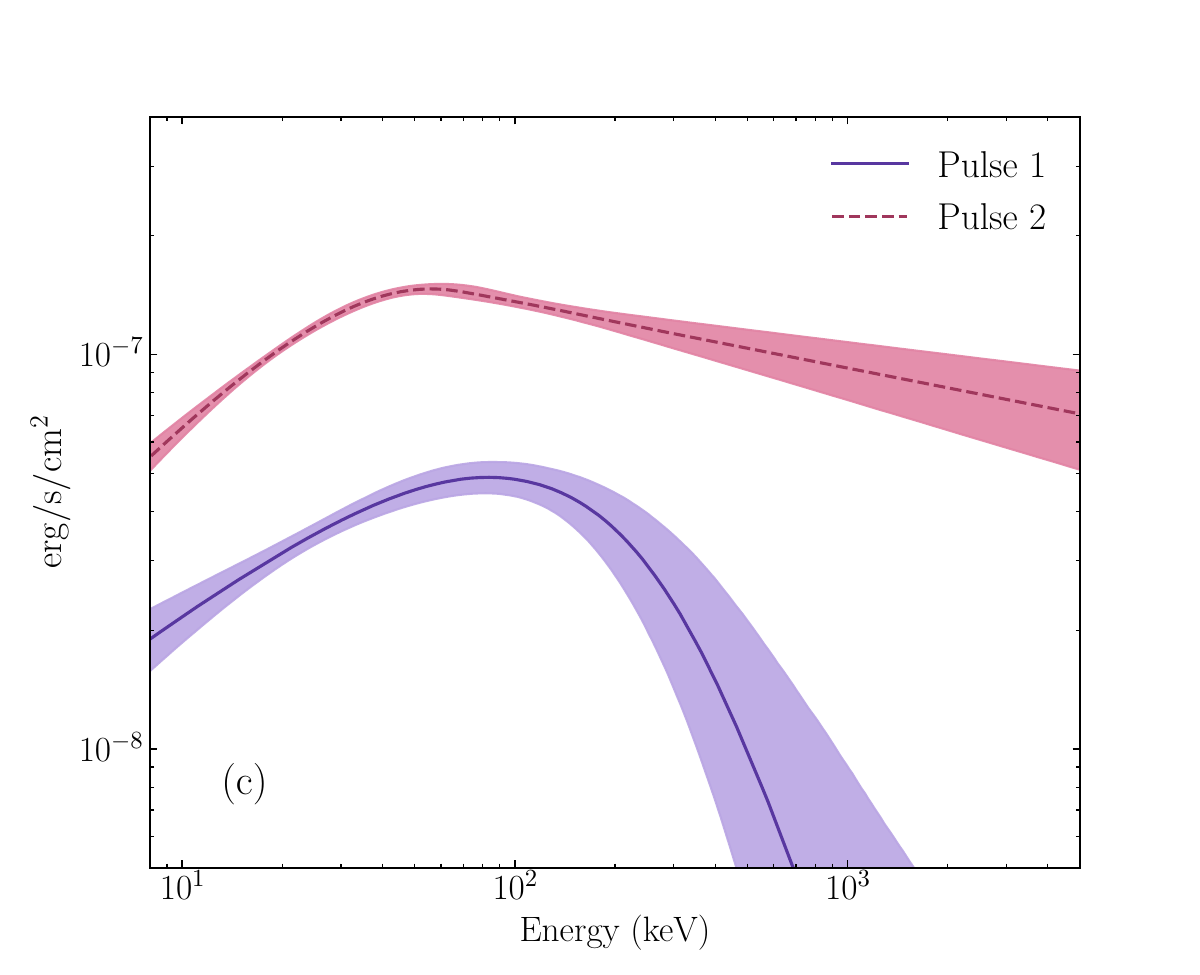}{0.5\textwidth}{} \hspace{-0.5cm}
  \fig{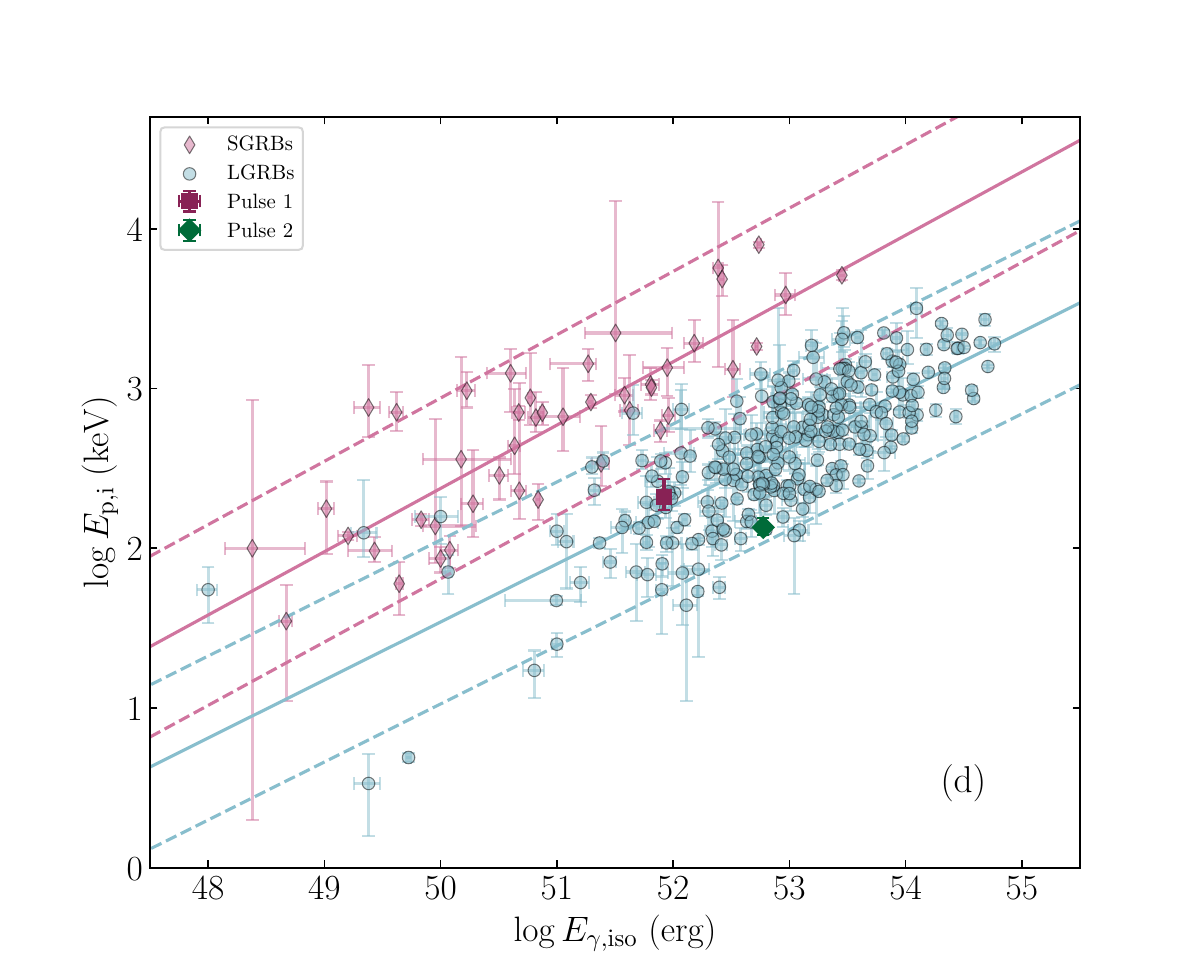}{0.5\textwidth}{}
} 
\caption{Spectral properties of the prompt emission. Panels (a) and (b) 
show the Fermi/GBM count spectra of Pulse I 
($t\in [-2.0,7.2]$ s) and Pulse II ($t\in [14.1,29.2]$ s), respectively. 
The spectra are fitted with the Band function, yielding the best-fit peak 
energies of $E_{\rm p}=85^{+25}_{-14}$ keV and 
$55^{+8}_{-6}$ keV for Pulse I and Pulse II, respectively. 
Panel (c) compares the corresponding spectral energy distributions 
of the two pulses. The solid and dashed curves denote the best-fit spectra 
of Pulse I and Pulse II, respectively, and the
shaded regions indicate the $1\sigma$ uncertainty regions. Panel (d) 
shows the locations of the two pulses on the $E_{\rm p,i}-E_{\gamma,\rm iso}$ 
plane, together with the comparison sample from 
\citet{Minaev:2020MNRAS.492.1919M}. The solid lines show the best-fit 
Amati relations for long and short GRBs, while the dashed lines indicate 
the corresponding $2\sigma$ regions.} 
\label{fig2}
\end{figure}

We performed pulse-resolved spectral fitting for both pulses using the open-source 
Bayesian spectral-fitting package \texttt{BaySpec}\footnote{\url{https://github.com/jyangch/bayspec}}, 
modeling each pulse spectrum with the Band function \citep{Band:1993ApJ...413..281B}. 
The spectra from n3, n4, and b0 were fitted jointly using the
PG-stat likelihood over 8--900 keV for the NaI detectors and
0.3--38 MeV for the BGO detector.
Panels (a) and (b) of Figure~\ref{fig2} show the count spectra and corresponding best-fit 
models for Pulse~I and Pulse~II, respectively. Figure~\ref{fig2}(c) compares their 
best-fit spectral energy distributions and the corresponding $1\sigma$ credible regions. 
The fitted observer-frame peak energies are $E_{\rm p}=85^{+25}_{-14}$ keV for 
Pulse I and $55^{+8}_{-6}$ keV for Pulse II. The low- and high-energy 
photon indices are ($\alpha,\beta$)=($-1.34^{+0.21}_{-0.18}$, $-4.43^{+1.26}_{-1.07}$) 
for Pulse~I and ($-1.08^{+0.15}_{-0.14}$, $-2.17^{+0.06}_{-0.09}$) for Pulse~II, respectively. 
The best-fit Band-function parameters of both pulses are summarized in Table~\ref{tab1}. 
Using the measured redshift $z=1.46$ \citep{Milne:2011GCN.11708....1M}, we calculated 
the fluence of each pulse by integrating its spectrum over $10/(1+z)$--$10000/(1+z)$ keV 
in the observer frame, corresponding to 10--10000 keV in the GRB rest frame. 
The resulting fluences are $S_{\gamma}=1.46^{+0.21}_{-0.16}\times10^{-6}\ {\rm erg\ cm^{-2}}$ 
for Pulse I and $S_{\gamma}=1.05^{+0.07}_{-0.07}\times10^{-5}\ {\rm erg\ cm^{-2}}$ 
for Pulse II, corresponding to isotropic-equivalent gamma-ray energies of 
$E_{\gamma,\rm iso}=8.34^{+1.21}_{-0.89}\times10^{51}$ erg and 
$E_{\gamma,\rm iso}=5.96^{+0.38}_{-0.37}\times10^{52}$ erg, respectively. Pulse II thus 
emitted approximately seven times more gamma-ray energy than Pulse I.

For comparison with the long GRB population, we placed the two pulses on the 
$E_{\rm p,i}-E_{\gamma,\rm iso}$ plane \citep{Amati:2002A&A...390...81A}, 
where $E_{\rm p,i} = E_{\rm p}(1+z)$. 
The resulting rest-frame peak energies are $E_{\rm p,i}=209^{+60}_{-35}$ keV for 
Pulse~I and $135^{+20}_{-15}$ keV for Pulse~II. As shown in Figure~\ref{fig2}(d), 
both pulses lie within the 2$\sigma$ region of the Amati relation for long GRBs, 
indicating that their spectral and energetic properties are representative of the 
long-GRB population. Recent pulse-resolved studies have shown that separated 
prompt-emission episodes within a GRB can exhibit distinct temporal and spectral 
properties, suggesting changes in central engine activity and dissipation conditions 
\citep{Li:2021ApJS..254...35L,Li:2026ApJS..283...47L}. In this context, the 
two separated pulses of GRB~110213A may point to a physical picture in which 
intermittent central engine activity launched two ejecta components. 
In the following sections, we investigate whether external shocks produced 
by multiple components can account for the complex multiwavelength afterglow.

\subsection{Afterglow phase}
\label{sec2.2}
We collected the optical afterglow data of GRB~110213A from 
\citet{Wang:2022ApJ...939...39W} and \citet{Cucchiara:2011ApJ...743..154C}. 
The \textit{Swift}/UVOT flux densities reported by \citet{Wang:2022ApJ...939...39W} 
were derived from the photometry using a UVOT GRB spectral model. We converted the 
ground-based AB magnitudes to flux densities using 
$F_\nu = 10^{-0.4(m_{\mathrm{AB}} + 48.60)}~\mathrm{erg~s^{-1}~cm^{-2}~Hz^{-1}}$. 
For the broad \textit{Swift}/UVOT white filter, we modeled the flux density at an 
effective frequency of $8.7\times10^{14}~\mathrm{Hz}$, following the \textit{Swift} 
Burst Analyser convention for a typical GRB spectrum. As an approximation, we grouped 
the \textit{Swift}/UVOT $v$-band photometry with the $V$-band data and the $r'$-band 
photometry with the $R$-band data. The \textit{Clear}-band photometry reported by 
\citet{Wang:2022ApJ...939...39W} was calibrated to the $R$ band, while the KAIT 
\textit{Clear}-band photometry from \citet{Cucchiara:2011ApJ...743..154C} was treated 
as approximately $R$-band data, given the similarity between the KAIT \textit{Clear} 
and $R$ bands \citep{deWet:2023A&A...671A.116D}. The \textit{Swift}/UVOT ultraviolet 
bands (\textit{uvm2}, \textit{uvw1}, and \textit{uvw2}) were excluded from the modeling 
because their rest-frame wavelength coverage is affected by Ly$\alpha$ absorption at $z=1.46$.

The XRT light curve in photon counting (PC) mode was obtained from the 
\textit{Swift}/XRT light-curve repository \citep{Evans:2007A&A...469..379E,Evans:2009MNRAS.397.1177E}. 
We applied absorption corrections to the observed 0.3--10 keV fluxes and their 
uncertainties using the conversion factors from the time-averaged PC mode spectral 
fit. The unabsorbed fluxes were converted to monochromatic flux densities at 1 keV 
assuming $F_\nu\propto\nu^{-\beta_X}$, with $\beta_X=0.84$. The photon index from 
the time-averaged PC-mode spectrum, $\Gamma_X=1.84^{+0.05}_{-0.04}$, is consistent 
with the late-time PC-mode value of $1.90^{+0.07}_{-0.05}$, supporting the use of 
a fixed spectral index for the flux conversion. All light curves were aligned to 
the Fermi/GBM trigger time by adding approximately 17 s to times originally referenced 
to the \textit{Swift}/BAT trigger.

\begin{figure}[ht!]
\gridline{\fig{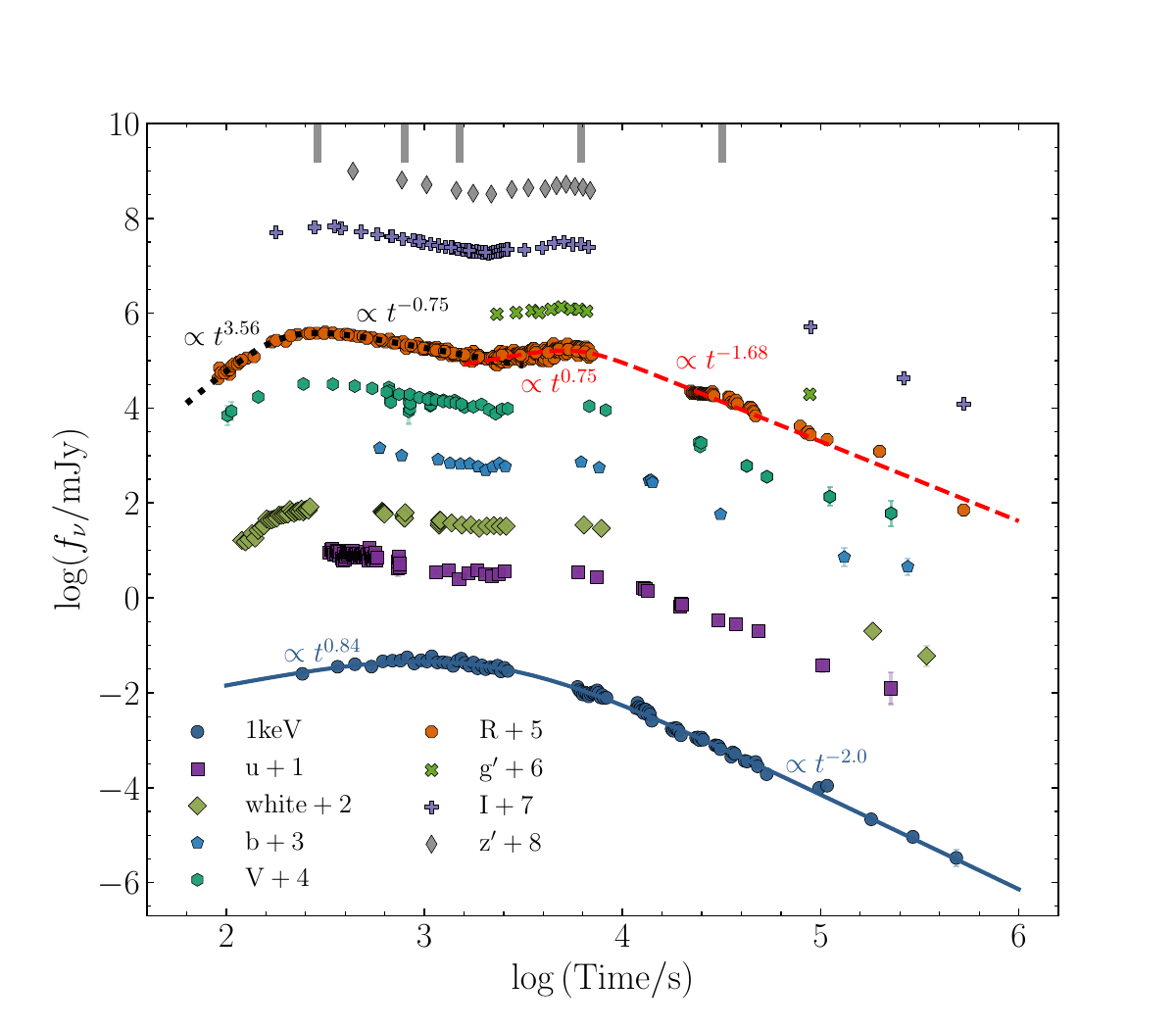}{1\textwidth}{}} 
\caption{Multi-wavelength afterglow light curves of GRB~110213A. 
For most observational data points, the error bars are too 
small to be visible. The optical data are vertically shifted for clarity. 
The solid curve represents the broken power-law fit to the 1 keV 
X-ray light curve. The dotted and dashed curves show the 
independently fitted models for the first and second bumps of the 
$R$-band light curve, respectively. The labeled temporal indices 
indicate the asymptotic slopes of the fitted broken power-law 
components. The gray vertical shaded bars mark the epochs selected 
for constructing the broadband spectra. Their widths are shown 
for visualization purposes only.}
\label{fig3}
\end{figure}

Figure~\ref{fig3} shows the multi-wavelength afterglow light curves of GRB~110213A. 
The optical emission exhibits a 
double-bump structure, most clearly in the combined $R$-band light curve, whereas 
the X-ray light curve is smoother and shows a single broad peak between the two 
optical bumps. This chromatic behavior is difficult to reconcile with a single
forward-shock model.

We fitted the first and second $R$-band bumps (hereafter Bumps I and II) and 
the X-ray light curve with a smoothly broken power-law function,
\begin{equation}
\label{eq1}
F_\nu(t)=F_0\left[
\left(\frac{t}{t_b}\right)^{\omega\alpha_1} 
+
\left(\frac{t}{t_b}\right)^{\omega\alpha_2}
\right]^{-1/\omega},
\end{equation}
where $F_0$ is the normalization, $t_b$ is the break
time, $\alpha_1$ and $\alpha_2$ are the asymptotic temporal indices, and $\omega$ 
controls the transition smoothness. Under this convention, a negative $\alpha_1$ 
corresponds to a rising segment. The temporal sampling immediately after the peak 
of $R$-band Bump II is insufficient to constrain the transition smoothness. When 
allowed to vary, $\omega$ is poorly constrained and tends toward large values 
corresponding to a sharp break. We therefore fix $\omega=2$ to obtain a stable 
phenomenological fit to Bump II. The best-fit parameters are listed in
Table~\ref{tab2}. For a light curve with $\alpha_1<0$ and $\alpha_2>0$, the 
peak time can be derived from 
$t_{\rm p}=t_b(-\alpha_1/\alpha_2)^{1/[\omega(\alpha_2-\alpha_1)]}$. Applying 
this relation to the fitted components gives $t_{\rm p,R,I}\simeq2.9\times10^2$ s,
$t_{\rm p,R,II}\simeq5.1\times10^3$ s, and $t_{\rm p,X}\simeq9.7\times10^2$ s. 
The two $R$-band bumps therefore have a peak time ratio of 
$t_{\rm p,R,II}/t_{\rm p,R,I}\simeq18$. Evaluating the two $R$-band components 
at their respective peak times gives a peak flux ratio of 
$F_{\rm R,p,II}/F_{\rm R,p,I}\simeq0.43$.

\cite{Wang:2022ApJ...939...39W} reported an early optical--X-ray spectral mismatch
in their phase-resolved spectral analysis. Before the second optical peak, the power-law 
spectrum inferred from the X-ray band overpredicts the optical flux when extrapolated 
to lower energies. At late times ($t\gtrsim 5600$ s), assuming that the optical and 
X-ray bands lie in the same spectral regime, they found that the temporal and spectral 
indices satisfy the closure relation predicted by the standard external-shock model 
for a constant-density interstellar medium (ISM). In addition, our empirical fit 
gives an early $R$-band rise of $F_\nu\propto t^{3.56\pm0.29}$, 
broadly consistent with the $F_\nu\propto t^3$ scaling expected during the 
coasting phase of an external shock in a constant-density 
medium. We therefore adopt a uniform ISM for the broadband afterglow modeling.

We constructed broadband spectra at five epochs centered at $T_1=290$ s, 
$T_2=800$ s, $T_3=1500$ s, $T_4=6200$ s, and $T_5=32000$ s, marked by the black 
shaded regions in Figure~\ref{fig3}. Because the multi-wavelength observations 
were not strictly simultaneous, the logarithmic flux density in each band 
was interpolated using cubic smoothing splines via the \texttt{UnivariateSpline} 
routine in \texttt{SciPy} and evaluated at the five epochs defined above.
The splines were weighted by $w_i=1/\sigma_{\log F_\nu,i}$ with a smoothing
factor $s=2N$, where $N$ is the number of data points in each band.
Bands requiring temporal extrapolation were excluded, and
no uncertainty intervals were computed for the interpolated
flux densities.

\section{Modeling and Results}
\label{sec3}
\subsection{Afterglow constraints on the shell-interaction scenario}
\label{sec3.1}
The presence of two prompt pulses and two optical bumps motivates us to consider 
a shell-interaction scenario. We investigate whether a single refreshed-shock sequence 
can simultaneously account for the double-peaked optical light curve and the smooth, 
broad X-ray peak within this framework. In this picture, the first optical bump 
arises from the external shock emission associated with the deceleration of the 
leading shell in the circumburst medium. The trailing shell, possessing a lower 
initial Lorentz factor, catches up with the decelerating blast wave only after 
the leading shell has slowed down sufficiently. The collision injects additional 
energy into the blast wave and produces a refreshed merged shell. If the swept-up 
external mass at the collision time is smaller than the characteristic deceleration 
mass of the merged shell, the refreshed outflow can subsequently enter a new 
deceleration phase and produce the second optical peak. A sufficiently violent 
collision may also generate a new pair of forward and reverse shocks, creating 
additional shock regions whose emission could contribute to the early X-ray 
afterglow \citep{Fu:2026arXiv260414341F}. We therefore use the observed optical 
peak time and peak flux ratios to place quantitative constraints on this 
interpretation.

We assume that the central engine ejects two shells with kinetic energies 
$E_{K,i}$, initial Lorentz factors $\Gamma_{0,i}$, and initial masses 
$M_{0,i}\simeq E_{K,i}/(\Gamma_{0,i}c^2)$, where $i=1$ and 2 correspond 
to the leading and trailing shells, respectively. 
The relative properties of the two shells are parameterized by
\begin{equation}
\label{eq2}
\zeta_E \equiv \frac{E_{K,2}}{E_{K,1}}, \qquad
\zeta_\Gamma \equiv \frac{\Gamma_{0,2}}{\Gamma_{0,1}}.
\end{equation}
The leading shell propagates into a uniform ISM and enters the BM self-similar 
phase after reaching its deceleration radius. The trailing shell 
remains in the coasting phase and eventually catches up with the decelerating 
leading shell. From energy and momentum conservation, the Lorentz factor of the 
merged shell can be written as
\begin{equation}
\label{eq3}
\Gamma_m =
\left[
\frac{\Gamma_{0,2} M_{0,2} + \Gamma_1(\tau_{\rm col}) M_1}
{M_{0,2}/\Gamma_{0,2} + M_1/\Gamma_1(\tau_{\rm col})}
\right]^{1/2},
\end{equation}
where $\tau_{\rm col}$ is the collision time, and $\Gamma_1(\tau_{\rm col})$ 
and $M_1 \simeq E_{K,1}/[\Gamma_1(\tau_{\rm col})c^2]$ are the Lorentz factor 
and effective inertial mass of the leading shell at this time, respectively. 
Hereafter, we adopt $\tau$ and $t$ to denote the source-frame lab time and 
observer time, respectively, which are related by $t=(1+z)(\tau-\frac{\mathcal{R}}{c})$ 
for emission at radius $\mathcal{R}$ along the line of sight. Since the 
collision occurs during the BM phase of the leading shell, its radius can be 
approximated as $\mathcal{R}_1(\tau) \simeq c\tau - \frac{c\tau}{8\Gamma_1^2(\tau)}$, 
whereas the trailing shell is still coasting, with 
$\mathcal{R}_2(\tau)\simeq c\tau-\frac{c\tau}{2\Gamma_{0,2}^2}$. The collision 
condition $\mathcal{R}_1(\tau_{\rm col}) = \mathcal{R}_2(\tau_{\rm col})$ then 
gives $\Gamma_1(\tau_{\rm col}) \simeq \Gamma_{0,2}/2$, where we have neglected 
the ejection delay between the two shells. Substituting this condition into 
Eq.~\eqref{eq3}, we obtain $\Gamma_m \simeq \Gamma_{0,2}\sqrt{\frac{1+\zeta_E}{4+\zeta_E}}$.

\begin{figure}[ht!]
\gridline{\fig{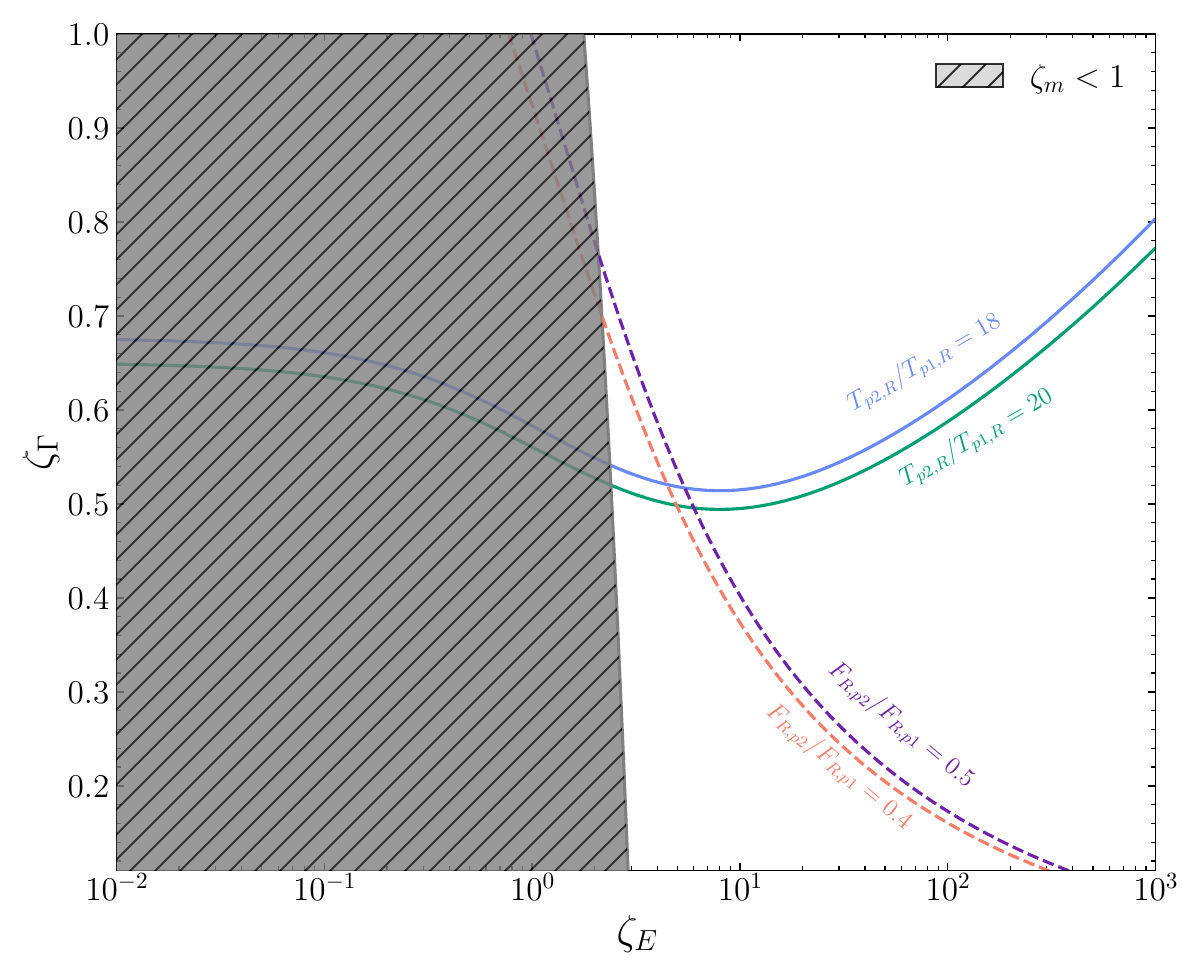}{0.8\textwidth}{}} 
\caption{Constraints on the kinetic energy and initial Lorentz factor 
ratios of the two shells from the $R$-band double-bump structure in 
the shell-interaction scenario. The solid curves 
represent the loci corresponding to the $R$-band peak time 
ratios of $t_{\rm p,R,II}/t_{\rm p,R,I}=18$ and 20, respectively. 
The dashed curves denote the loci corresponding to 
the $R$-band peak flux ratios of $F_{\rm R,p,II}/F_{\rm R,p,I}=0.4$ 
and 0.5, respectively, calculated assuming $p=2.5$. The gray 
hatched region marks the parameter space with $\zeta_m<1$, which is 
excluded by the dynamical requirement adopted in this work.}
\label{fig4}
\end{figure}

Based on the empirical fit to the $R$-band light curve presented in 
Section~\ref{sec2.2}, the peak time ratio $t_{\rm p,R,II}/t_{\rm p,R,I}$ and peak 
flux ratio $F_{\rm R,p,II}/F_{\rm R,p,I}$ of the two $R$-band bumps are $\simeq 18$ 
and 0.43, respectively. For relativistic ejecta decelerating in a uniform external 
medium, the observer-frame deceleration time satisfies
\begin{equation}
\label{eq4}
t_{\rm dec} \propto (1+z)n^{-1/3}E_K^{1/3} \Gamma_0^{-8/3},
\end{equation}
where $n$ is the circumburst density. Associating the two optical peaks with 
the deceleration of the leading and merged shells, respectively, we express their peak 
time ratio as
\begin{equation}
\label{eq5}
\frac{t_{\rm p,R,II}}{t_{\rm p,R,I}} = \left(\frac{E_{K,1}+E_{K,2}}{E_{K,1}}\right)^{1/3} 
\left(\frac{\Gamma_m}{\Gamma_{0,1}}\right)^{-8/3}=
\zeta_\Gamma^{-8/3} \frac{(4+\zeta_E)^{4/3}}{1+\zeta_E}.
\end{equation}
Here, we assume that the external density is the same for both deceleration phases. 
The solid curves in Figure~\ref{fig4} illustrate the parameter tracks satisfying 
$t_{\rm p,R,II}/t_{\rm p,R,I}=18$ and 20, respectively.

The second constraint is obtained from the peak flux contrast. In the slow-cooling 
regime ($\nu_m < \nu_R < \nu_c$), the flux density at peak time scales as
\begin{equation}
\label{eq6}
F_{\nu,p} \propto
E_K \Gamma_0^{2(p-1)} n^{(p+1)/4}
\epsilon_B^{(p+1)/4}
\epsilon_e^{p-1},
\end{equation}
where $p$ is the power-law index of the shock-accelerated electron distribution, 
$\epsilon_e$ and $\epsilon_B$ denote the fractions of the shock internal energy 
carried by electrons and magnetic fields, respectively. 
Assuming the same $p$, $\epsilon_e$, and $\epsilon_B$ for both episodes, 
the $R$-band flux ratio between Bumps I and II is primarily determined by 
$\zeta_\Gamma$ and $\zeta_E$, and can be written as
\begin{equation}
\label{eq7}
\frac{F_{\rm R,p,II}}{F_{\rm R,p,I}} =
\zeta_\Gamma^{2(p-1)} \frac{(1+\zeta_E)^p}{(4+\zeta_E)^{p-1}}.
\end{equation}
The dashed lines in Figure~\ref{fig4} indicate the parameter tracks for 
$F_{\rm R,p,II}/F_{\rm R,p,I}=0.4$ and 0.5 (for $p = 2.5$), respectively.

To ensure that the second optical peak can be interpreted as the deceleration 
signature of the merged shell, we further impose a dynamical consistency 
condition. At the collision time, the swept-up mass of the external shock 
is estimated as $m_{1,\rm sw} \simeq E_{K,1}/[\Gamma_1^2(\tau_{\rm col})c^2]$. 
For the 
merged shell, the characteristic deceleration mass is approximated as 
$m_{m,\rm dec} \simeq (M_{0,1}+M_{0,2})/ \Gamma_m$. We introduce the 
dimensionless mass ratio $\zeta_m \equiv m_{m,\rm dec}/m_{1,\rm sw}$ 
and require $\zeta_m > 1$. This criterion ensures that, at the collision 
time, the swept-up mass is not yet sufficient to decelerate the 
merged shell. The shaded region in Figure~\ref{fig4} marks the 
parameter space excluded by this requirement. 

The combined constraints from peak time ratio, peak flux ratio, and 
dynamical consistency significantly restrict the parameter space. The 
allowed region favors a trailing shell with a lower Lorentz factor 
but larger kinetic energy, with $\zeta_\Gamma \simeq 0.5$ and 
$\zeta_E \simeq 5$. Following \citet{Zhang:2002ApJ...566..712Z}, 
the transition between mild and violent collisions depends 
primarily on the energy ratio and the relative Lorentz factor 
of the two shells. In our case, $\Gamma_{0,2}/\Gamma_1(\tau_{\rm col})\simeq2$, 
which corresponds to a relative Lorentz factor of $\Gamma_{\rm rel}\simeq5/4$. 
Together with $\zeta_E\simeq5$, these values place the collision 
in the violent regime for a spreading trailing shell.
 
The constraints above imply $\Gamma_1 \simeq \Gamma_{0,2}/2 \simeq 
\zeta_\Gamma\Gamma_{0,1}/2$ at the collision time. Using the BM scaling 
$\Gamma_1(t)\simeq\frac{\Gamma_{0,1}}{2}(t/t_{\rm dec})^{-3/8}$ 
in the observer frame, we can estimate $t_{\rm col} \simeq \zeta_\Gamma^{-8/3}
t_{\rm dec}\simeq 6.3~t_{\rm dec}$. For $t_{\rm dec}\simeq290$ s, 
this gives $t_{\rm col}\simeq1.8\times10^3$ s, approximately 1.9 times 
the X-ray peak time of $\simeq9.7\times10^2$ s. The accuracy of this estimate 
depends on the adopted BM normalization and the inferred $\zeta_\Gamma$, 
with the shell ejection delay neglected.  This timing mismatch disfavors 
the specific refreshed-shock construction in which both optical peaks arise 
from dynamical deceleration with unchanged shock microphysical parameters. 
This result motivates us to model the multi-wavelength afterglow as the 
superposition of emission from two approximately independent jets.

\subsection{Two-jet modeling of the multi-wavelength afterglow}
\label{sec:3.2}
Given the difficulty of the shell-interaction scenario in explaining 
the X-ray evolution, we interpret the afterglow as the superposition 
of two external shocks that evolve independently in a uniform ISM 
environment. Hereafter, the first and second ejecta components are 
referred to as Jet I and Jet II, respectively. In this framework, the 
deceleration of Jet I produces the first optical bump, whereas 
Jet II dominates the later optical rebrightening. The two prompt 
pulses are assumed to be associated with internal dissipation from 
Jet I and Jet II, respectively.

We calculate the dynamics of each forward shock following
\citet{Huang:1999MNRAS.309..513H}. We assume that all swept-up
electrons are accelerated to a power-law distribution
$dN_e/d\gamma_e\propto\gamma_e^{-p}$ between $\gamma_{\min}$ and
$\gamma_{\max}=10^8(B'/1\,{\rm G})^{-1/2}$
\citep{Huang:2000ApJ...543...90H}, where $B'$ is the comoving magnetic
field strength. For $p$ close to 2, the mean electron energy is
sensitive to the upper cutoff \citep{Granot:2006MNRAS.370.1946G}. At
each dynamical step, we solve for $\gamma_{\min}$ by bisection so that
the mean kinetic energy of the injected electrons satisfies
$\langle\gamma_e-1\rangle m_e c^2=\epsilon_e(\Gamma-1)m_p c^2$. The
synchrotron emission is computed following
\citet{Sari:1998ApJ...497L..17S}, assuming synchrotron-only cooling.

For each jet component, the free parameters are the isotropic-equivalent 
kinetic energy $E_{\rm K,iso}$, initial Lorentz factor $\Gamma_0$, jet 
opening angle $\theta_{j}$, power-law index $p$ of the shock-accelerated 
electron distribution, and the shock microphysical parameters 
$\epsilon_{e}$ and $\epsilon_{B}$. The circumburst density $n$ is shared 
by the two components. We fix the Galactic foreground
extinction to $E(B-V)_{\rm MW}=0.326$ mag, corresponding to
$A_{V,\rm MW}=1.01$ mag for $R_V=3.1$
\citep{Schlegel:1998ApJ...500..525S}, and adopt the extinction law of
\cite{Fitzpatrick:1999PASP..111...63F} to describe its wavelength
dependence. The host-galaxy extinction $A_{V,\rm host}$ is treated as a free
parameter and modeled using the average Small Magellanic Cloud Bar extinction
curve with $R_V=2.74$ \citep{Gordon:2003ApJ...594..279G}. The corresponding 
extinction curves are calculated using the \texttt{dust\_extinction} Python 
package \citep{Gordon:2024JOSS....9.7023G} 
\footnote{\url{https://github.com/karllark/dust\_extinction}}.
We assume an on-axis viewing geometry, in which the observer lies on 
the common symmetry axis of the two jet components ($\theta_v=0$). 
The multi-wavelength afterglow is fitted using a Markov Chain Monte 
Carlo (MCMC) method with a Gaussian likelihood function. 
Uniform priors are adopted for the sampled parameters over 
the ranges listed in Table~\ref{tab3}.  We use 50 walkers with $10^5$
steps per walker, discarding the first $3\times 10^4$ steps as burn-in.
To account for possible cross-calibration differences among instruments, we add a 
10\% systematic uncertainty in quadrature to each flux density error.

Both jets are modeled as filled cones without lateral expansion. 
Each jet has a uniform initial kinetic energy per unit solid angle 
throughout its cone, including the overlapping region. We impose the 
condition $\theta_{j,2}>\theta_{j,1}$ so that the outer portion of 
Jet~II can propagate into the undisturbed circumburst medium. Parameter 
sets violating this condition are rejected during the MCMC sampling. 
For the remaining allowed parameter space, we adopt a zeroth-order 
approximation by applying an angularly averaged correction to the 
circumburst density encountered by Jet II, 
\begin{equation}
\label{eq8}
n_{\rm cor} =
\left(
1-\frac{1-\cos\theta_{j,1}}{1-\cos\theta_{j,2}}
\right) n.
\end{equation}
The density $n_{\rm cor}$ is used to calculate both the dynamics 
and emission of Jet II. The Doppler-weighted emission from each jet is 
integrated over its equal-arrival-time surface from the jet axis to its 
outer edge, and the resulting flux densities are summed. In reality, 
the medium encountered by Jet II is likely to be more complicated, as 
the propagation of Jet I modifies the density, velocity, and pressure 
distributions of the surrounding material. A self-consistent treatment 
of this process would require relativistic hydrodynamic simulations.

\begin{figure}[ht!]
\gridline{\fig{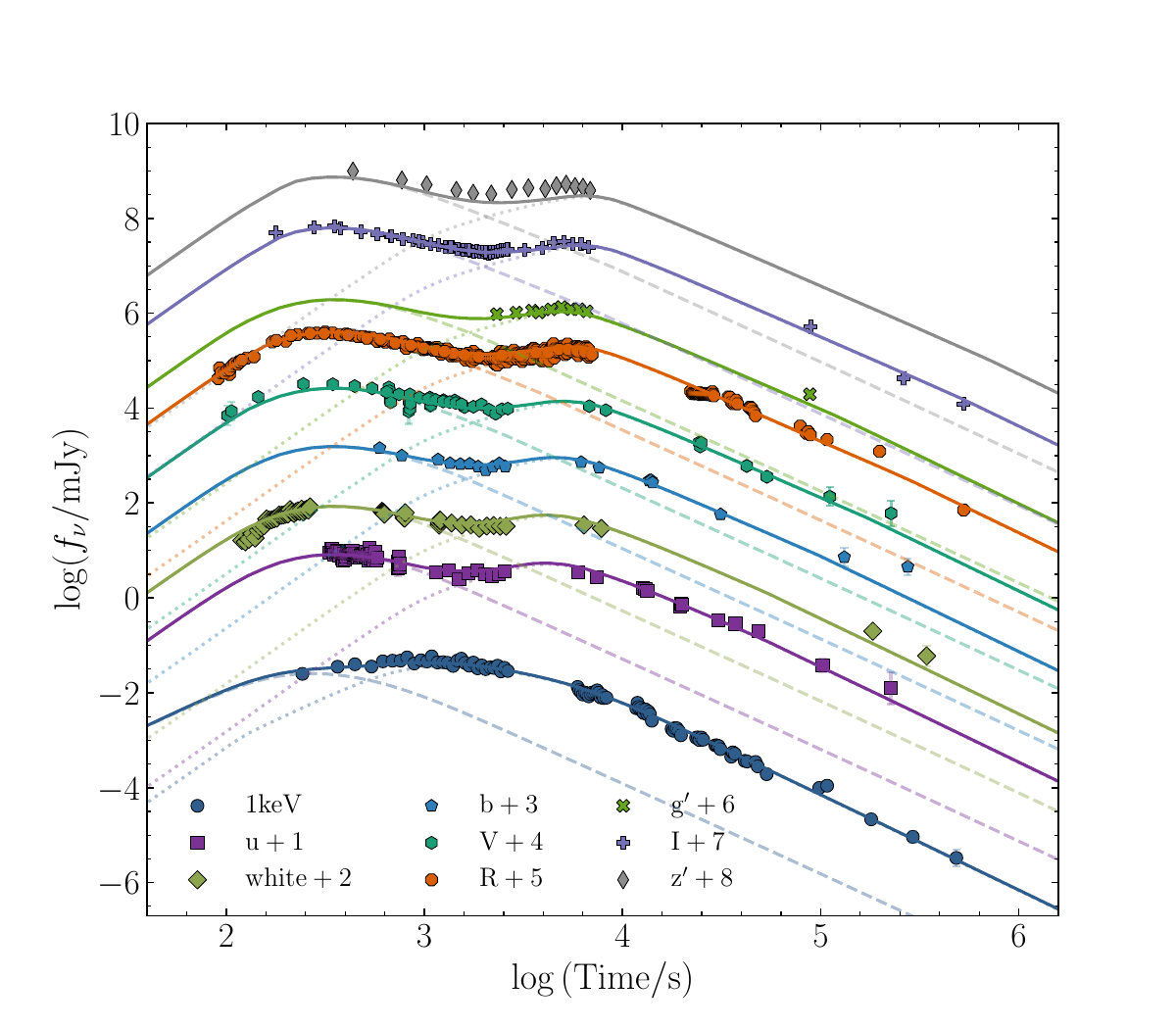}{0.9\textwidth}{}} 
\caption{Multi-wavelength afterglow light curves of GRB~110213A modeled 
with the two-jet model. The optical light curves have been vertically 
shifted for clarity. The solid curves show the total flux from the two 
components, while the dashed and dotted curves show the individual 
contributions from Jet I and Jet II, respectively. The model provides 
a good description of the first optical bump, the later optical 
rebrightening, and the broad X-ray peak.}
\label{fig5}
\end{figure}

\begin{figure}[ht!]
\gridline{\fig{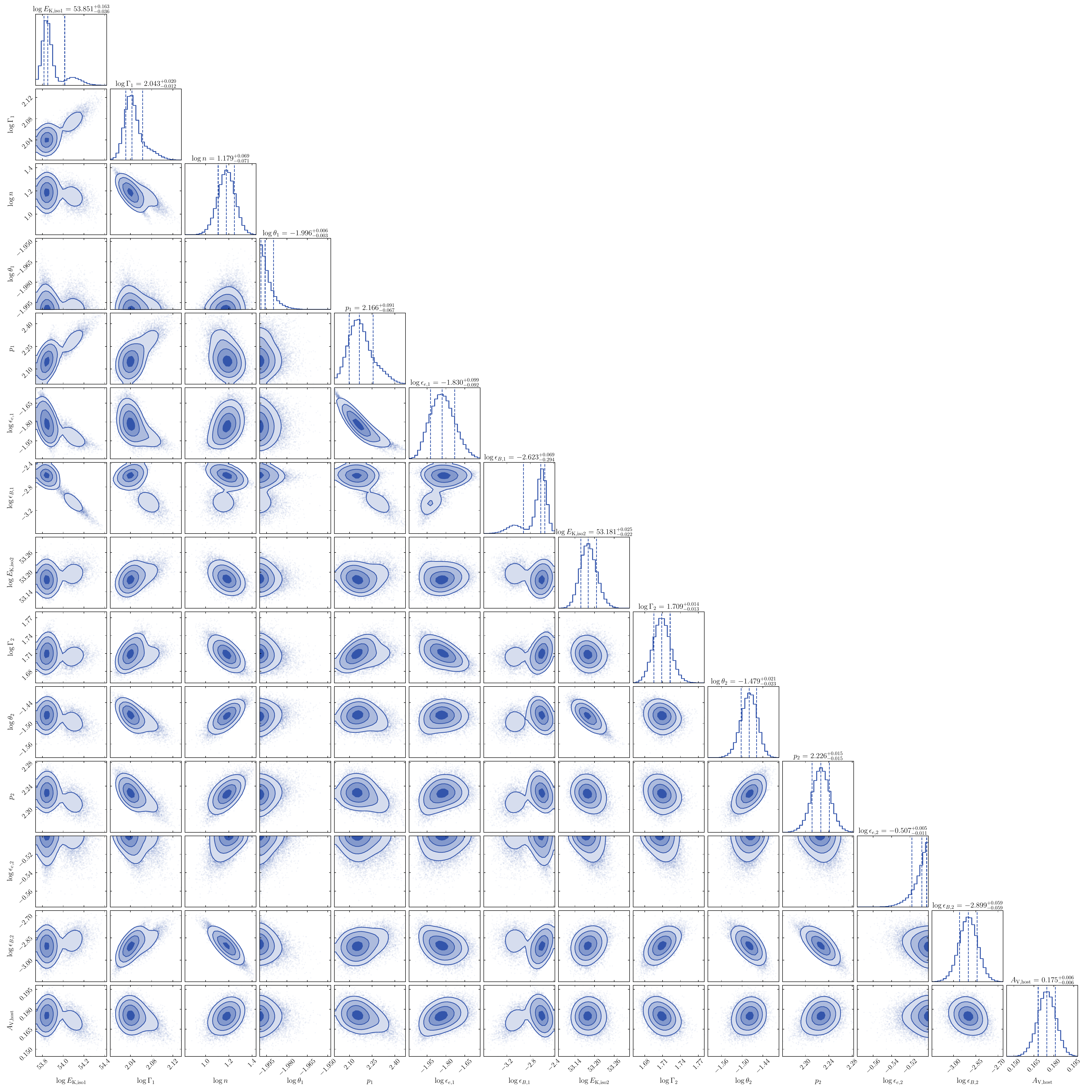}{1\textwidth}{}} 
\caption{Corner plot of the posterior distributions from the 
MCMC fit to the multi-wavelength afterglow with the two-jet model. The 
dashed lines mark the median values and the 16th and 84th percentiles. 
The contours indicate the corresponding $1\sigma$, $2\sigma$, and 
$3\sigma$ regions.}
\label{fig6}
\end{figure}

The multi-wavelength light curves calculated using the
posterior median parameters are presented in Figure~\ref{fig5},
while the posterior distributions of the model parameters are shown 
in Figure~\ref{fig6} and the parameter values are listed in 
Table~\ref{tab3}. The quoted posterior uncertainties are 
conditional on the adopted two-jet model, the flux-conversion prescriptions, 
and the systematic uncertainty included to account for possible 
cross-calibration differences. For some parameters, the post-burn-in 
chain length is less than 50 times the estimated integrated autocorrelation 
time, a value commonly used as an empirical threshold for assessing 
convergence \citep{Fraija:2026arXiv261032861F}. Given the computational 
cost of sampling the 14-dimensional parameter space and the absence of 
apparent long-term drift on visual inspection of the parameter traces,
we did not extend the sampling further.

Evaluating the two-jet model at the posterior median parameters 
yields $\chi^2=1360.1$ for 655 degrees of freedom (669 data points and 
14 free parameters), corresponding to a reduced chi-square of $\chi^2/\rm dof=2.08$. 
The normalized residuals in logarithmic flux density are defined as 
$r_i=(y_i-y_{{\rm mod},i})/\sigma_{{\rm tot},i}$, where $y_i=\log F_{\nu,i}$ 
and $\sigma_{{\rm tot},i}$ is the total uncertainty included in the likelihood 
function. Across the 1~keV, $u$, white, $b$, $V$, $R$, and $I$ bands, the mean 
normalized residuals span -0.60 to 0.86. In contrast, the $z'$ band shows the 
largest positive mean residual of 4.93, followed by the $g'$ band at 2.26. 
We also examine the original $R$, $r'$, and \textit{Clear} band data separately, 
obtaining mean normalized residuals of -0.44, -0.64, and -0.62, respectively.
The small differences between these mean residuals support
combining the three data sets into a single light curve.
 
The inferred parameters favor Jet I with a higher initial Lorentz
factor and narrower opening angle, together with a slower and wider 
Jet II. The first optical bump is associated with the deceleration 
of Jet I, whereas Jet II rises more gradually and dominates the late-time 
afterglow. In the X-ray band, the superposition of the decaying emission 
from Jet I and the rising emission from Jet II results in a smooth, broad 
peak rather than the double-peaked structure seen in the optical bands. 
The later optical rebrightening is mainly associated with the passage 
of the characteristic synchrotron frequency $\nu_m$ of Jet II through 
the optical band.
This interpretation can be examined using the characteristic-frequency 
crossing timescale. For a forward shock propagating in a uniform ISM 
during the BM deceleration phase, the observer time when $\nu_m$ 
crosses the observing frequency can be approximated as 
\citep{Sari:1998ApJ...497L..17S,Deng:2026ApJ..1000...97D}
\begin{equation}
\label{eq9}
t_m \simeq
4.65 \times 10^3
\left(1+z\right)^{1/3}
\left(\frac{p-2}{p-1}\right)^{4/3}
\left(\frac{\epsilon_e}{0.1}\right)^{4/3}
\left(\frac{\epsilon_B}{0.01}\right)^{1/3}
\left(\frac{E_{\rm K,iso}}{10^{53}\ {\rm erg}}\right)^{1/3}
\left(\frac{\nu}{10^{15}\ {\rm Hz}}\right)^{-2/3}
{\rm s}.
\end{equation}
Using the posterior median parameters of Jet II, we obtain 
$t_m\sim3\times10^3$~s for the $R$ band, which is broadly consistent
with the observed second $R$-band peak at $\sim5\times10^3~{\rm s}$. The
difference between these two timescales is expected because the analytic
estimate is based on local shock dynamics, whereas the numerical calculation
includes the equal-arrival-time surface effect, which can delay the observed
peak time \citep{Huang:2007ChJAA...7..397H}. 

\begin{figure}[ht!]
\gridline{\fig{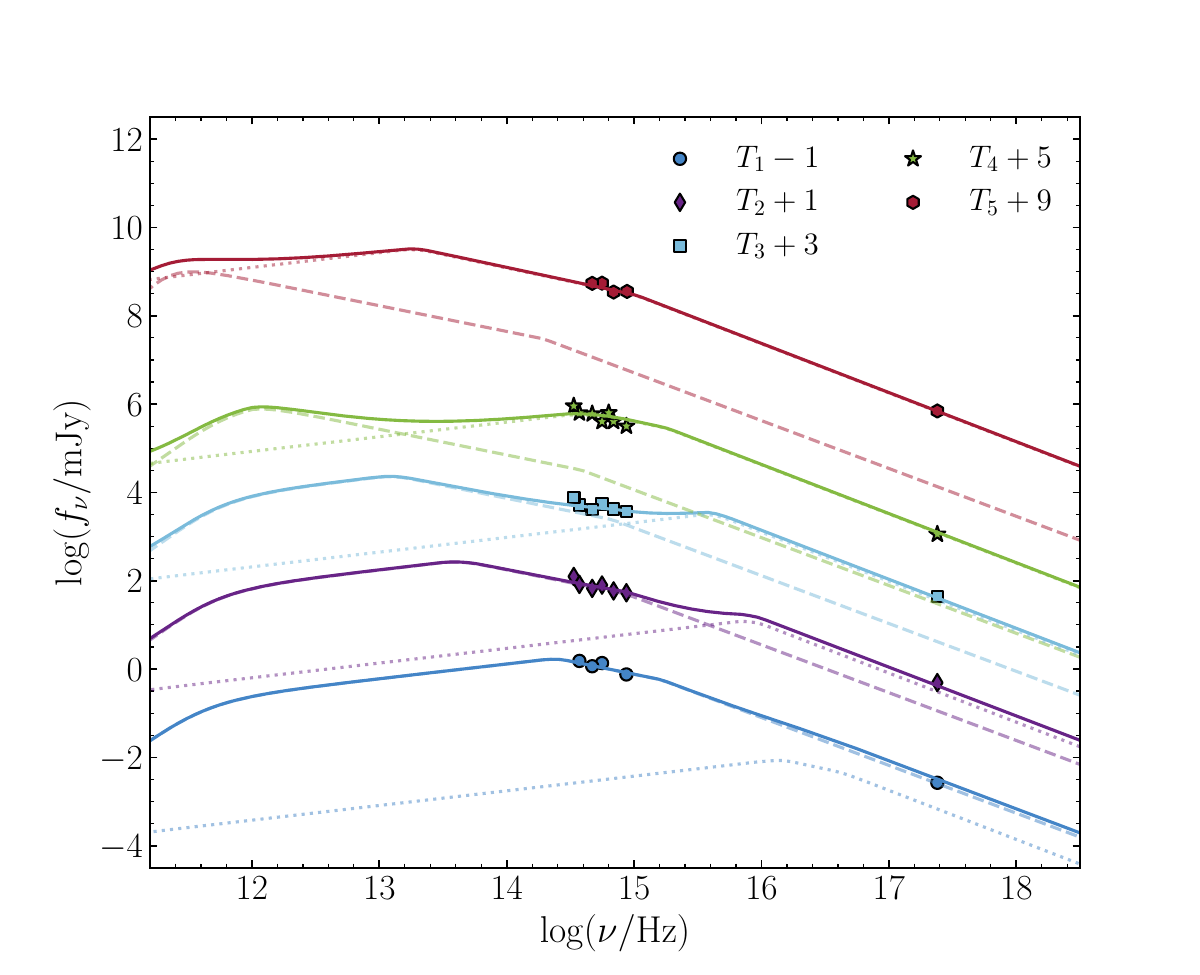}{1\textwidth}{}} 
\caption{Broadband spectra of GRB~110213A at the five epochs indicated 
in Figure~\ref{fig3}. For each epoch, the flux densities are evaluated 
at its central time. The solid curves show the total emission predicted 
by the two-jet model, while the dashed and dotted curves 
show the individual contributions from Jet I and Jet II, respectively. 
For clarity, the spectra are vertically shifted by the offsets indicated 
in the legend.}
\label{fig7}
\end{figure}

Figure~\ref{fig7} shows the broadband spectra at the five epochs marked in 
Figure~\ref{fig3}. The model spectra are calculated using the same 
posterior median parameters adopted for the light curve modeling in 
Figure~\ref{fig5}. Because the broadband spectra are reconstructed from the 
light-curve data used in the fit, the comparison provides a consistency check. 
The 1~keV flux densities were converted from the 0.3--10~keV fluxes using 
the fixed spectral index adopted in Section~\ref{sec2.2}. Near the 
common jet axis, the observer-frame injection and cooling frequencies 
$(\nu_m,\nu_c)$ are $(2.0\times10^{14},1.5\times10^{15})$~Hz for Jet~I and
$(1.6\times10^{16},4.3\times10^{16})$~Hz for Jet~II at $T_1=290$~s,
evolving to $(9.8\times10^{12},6.8\times10^{14})$~Hz and
$(3.7\times10^{15},4.2\times10^{15})$~Hz, respectively, at
$T_3=1500$~s. At both epochs, the $R$ band lies between $\nu_m$
and $\nu_c$ for Jet~I and below $\nu_m$ for Jet~II, while 1~keV
lies above both breaks for each jet. At $T_3$, Jet~II dominates
the X-ray emission, whereas Jet~I dominates the optical emission. 
Extrapolating the Jet~II X-ray power law to the optical band 
substantially overpredicts the observed flux. Jet~II eventually dominates 
both bands at late times. This evolution agrees with
\citet{Wang:2022ApJ...939...39W}, who identified an early
optical--X-ray spectral mismatch followed by broadband emission
consistent with a common external-shock origin after the second
optical peak.

\section{Discussion}
\label{sec4}
The two-jet interpretation explored here is related to previous studies
connecting distinct prompt-emission episodes with multiple afterglow
components, including GRB~240529A \citep{Sun:2024ApJ...976L..20S}, 
GRB~060729 \citep{Geng:2025ApJ...984L..65G} and GRB~250129A 
\citep{Akl:2026arXiv260308555A}. GRB~110213A represents a more 
compact temporal sequence, in which its two prompt pulses are separated 
by only a brief quiescent interval, while its multi-wavelength afterglow 
exhibits clear chromatic evolution. As shown in Section~\ref{sec3.1}, 
a shell-interaction scenario can reproduce the optical peak time and 
peak flux ratios under simple analytic scalings, but the inferred 
collision time is difficult to reconcile with the observed timing 
of the early X-ray rise and peak. We therefore interpret the afterglow 
as the superposition of two approximately independent external shocks 
associated with the two prompt-emission episodes. This interpretation 
complements previous models based on cascade radiation 
\citep{Wang:2022ApJ...939...39W} and magnetized thick-shell reverse-shock 
emission \citep{Kusafuka:2025MNRAS.544.3115K} proposed for GRB~110213A.
In the latter scenario, multiple emission components arise from 
the forward and reverse shocks driven by a single magnetized outflow, a 
picture also explored by \cite{Fraija:2018ApJ...859...70F} for the optical 
flashes and longer-lived afterglows of GRB 080319B and GRB 130427A.

For the posterior median parameters in Table~\ref{tab3}, the overlapping
region ($\theta \leq \theta_{j,1}$) subtends about 9\% of the solid angle
of Jet~II. To quantify its contribution to the modeled Jet~II emission,
we restrict the equal-arrival-time surface integration to this region
while keeping the shock dynamics fixed. Near the X-ray peak
($t \simeq 970$~s), this region accounts for about 55\% of the Jet~II
flux density at 1~keV, consistent with relativistic beaming toward the
on-axis observer. Near the second optical peak
($t \simeq 5.1\times10^3$~s), the corresponding fractions are 13\%
at 1~keV and 18\% in the $R$ band. At $t \simeq 10^4$~s, both
fractions drop to about 9\%, close to the geometric solid-angle fraction.
Thus, near the early X-ray peak, roughly half of the modeled Jet~II
flux density at 1~keV originates from the region previously swept by Jet~I.
By the second optical peak, most of the Jet~II emission in both bands
comes from outside the Jet~I cone. We treat the two shocks separately
and approximate the effect of Jet~I on the medium encountered by Jet~II
through an angularly averaged density. The inferred kinetic energies
are therefore conditional on the adopted jet geometry and density prescription.

The pulse-resolved spectra show that Pulse I is harder than Pulse II, with
$E_{\rm p,i}=209^{+60}_{-35}$ keV and
$135^{+20}_{-15}$ keV, respectively, while the afterglow modeling
yields $\Gamma_{0,1}>\Gamma_{0,2}$. Although the observed $E_{\rm p,i}$
depends on multiple physical factors and is not solely determined by the
bulk Lorentz factor, this ordering is consistent with the proposed
Pulse I--Jet I and Pulse II--Jet II association. Under this tentative
correspondence, we estimate the prompt radiative efficiency of each jet
component by combining the pulse-resolved $E_{\gamma,\rm iso}$ with the
$E_{\rm K,iso}$ inferred from the afterglow modeling. The radiative
efficiency is defined as
$\eta_\gamma=E_{\gamma,\rm iso}/(E_{\gamma,\rm iso}+E_{\rm K,iso})$.
Propagating the reported prompt-energy uncertainties and the 
afterglow kinetic-energy posterior samples through this relation gives 
median values and 16th--84th percentile intervals of 
$\eta_{\gamma,1}=(1.14^{+0.21}_{-0.32})\%$ for Jet I and 
$\eta_{\gamma,2}=(28.17^{+1.68}_{-1.70})\%$ for Jet II. 
These efficiencies and their uncertainty intervals are conditional on 
the proposed pulse--jet association and the assumed jet geometry. 
The quoted intervals do not include model systematic uncertainties. 
Thus, Jet I retained a larger fraction of its energy in kinetic form, 
whereas Jet II converted a larger fraction into prompt gamma-ray emission.

The inferred differences in Lorentz factor and prompt radiative efficiency 
could be related to differences in magnetization and baryon loading between the 
two jet components during their propagation through the collapsar envelope. 
Numerical simulations of hydrodynamic GRB jets suggest that local fluid 
instabilities can entrain cocoon material into the jet, thereby increasing its 
baryon loading \citep{Gottlieb:2021MNRAS.500.3511G}. Even subdominant 
toroidal magnetic fields can stabilize the jet boundary and suppress 
jet--cocoon mixing \citep{Gottlieb:2020MNRAS.498.3320G}. Within this 
qualitative picture, Jet I could have experienced less mixing,
possibly due to a higher degree of magnetization, allowing it to maintain a
larger Lorentz factor. In contrast, 
Jet II may have been less magnetized and therefore more susceptible 
to the mixing and baryon loading, reducing its bulk Lorentz factor. 
In an internal shock scenario, incomplete dissipation of a non-negligible 
magnetic-energy fraction, together with a modest Lorentz factor 
contrast among the discrete shells, may reduce the prompt radiative 
efficiency of Jet I \citep{Fan:2004MNRAS.354.1031F,Kobayashi:1997ApJ...490...92K}. 
A larger internal velocity contrast in Jet II may contribute to its higher 
prompt radiative efficiency \citep{Kobayashi:1997ApJ...490...92K}. This 
scenario may help explain the contrasting Lorentz factors and prompt radiative 
efficiencies of the two components, with Jet II being slower than Jet I but 
radiating more efficiently, and may suggest temporal evolution 
of the central engine outflow between the two ejection episodes.

Our broadband modeling yields a relatively low initial Lorentz factor for Jet II, 
$\Gamma_{0,2}\simeq50$, comparable to that inferred for the later jet 
component of GRB~240529A \citep{Sun:2024ApJ...976L..20S}. Such a low 
Lorentz factor facilitates the temporal separation of the external-shock emission
from Jet II and the leading afterglow component. With other parameters fixed, 
we have $t_{\rm dec}\propto\Gamma_0^{-8/3}$, and a smaller $\Gamma_0$ therefore delays 
the afterglow onset, allowing the leading external shock to fade before 
the later component becomes prominent. If the later jet instead carried a higher 
Lorentz factor, it could interact with the leading outflow on a shorter 
timescale, depending on the launch delay, and evolve toward a single effective 
blast wave \citep{Geng:2025ApJ...984L..65G}. The associated dissipation could 
blend with the prompt emission or appear as early X-ray flares 
\citep{Kobayashi:1997ApJ...490...92K,Fan:2005MNRAS.364L..42F,
Geng:2025ApJ...984L..65G}, leaving no clearly separated afterglow 
component. A weaker later jet could also be outshone by the emission 
from the leading shock. Together, these effects could help explain why some 
GRBs with multiple prompt-emission episodes do not show distinct 
afterglow rebrightenings. The low initial Lorentz factors inferred 
for the later jet components of GRB~110213A and GRB~240529A, both 
of order a few tens, contrast with the $\Gamma_0\gtrsim100$ commonly 
inferred for GRB outflows \citep{Ghirlanda:2018A&A...609A.112G}. 
These results suggest a broad distribution of initial Lorentz factors across 
the GRB population \citep{Granot:2006MNRAS.366L..13G}, reflecting the diversity 
of GRB jet properties.

\section{Conclusion}
\label{sec5}
We investigated GRB~110213A using pulse-resolved spectral analysis and 
broadband afterglow modeling. Our results support an interpretation in 
which the two prompt-emission episodes are associated with two jet 
components, each of which drives an approximately independent 
forward shock in a uniform circumburst medium. The afterglow fit favors a 
narrower, faster first jet component 
together with a wider, slower second component. In this scenario, the 
later optical rebrightening arises mainly from the passage of the 
characteristic synchrotron frequency of the second component through 
the optical bands. Under the proposed pulse--jet association, the 
contrast in prompt radiative efficiency suggests that the two jet 
components experienced different energy dissipation processes, possibly 
related to variations in baryon loading, magnetization, or internal 
velocity structures.

Radio and millimeter observations would improve constraints on the 
low-frequency synchrotron spectrum, particularly the characteristic and 
self-absorption frequencies. These measurements would in turn tighten 
estimates of the circumburst density, ejecta kinetic energies, and
microphysical parameters, thereby reducing the uncertainties in the 
inferred prompt radiative efficiencies. Testing this interpretation 
in similar events requires rapid localization and timely broadband 
follow-up. The transient-discovery and rapid-alert capabilities of 
the Einstein Probe \citep{Yuan:2025SCPMA..6839501Y} and the Space-based 
multiband astronomical Variable Objects Monitor 
\citep{Wei:2016arXiv161006892W} can support such coordinated observations. 
Joint analyses of prompt emission and multi-wavelength afterglows can 
provide stronger constraints on the connection between GRB jet properties 
and the activity history of the central engine.

\section*{acknowledgements}
We thank the anonymous referee for helpful comments and
suggestions. This study was supported by the National Natural
Science Foundation of China (Grant Nos. 12233002, 12622309, 12273113 and 12393812), 
by the National Key R\&D Program of China (2024YFA1611704), 
and by the Strategic Priority Research Program of the Chinese Academy of 
Sciences (grant No. XDB0550400). JJG acknowledges support from the Youth 
Innovation Promotion Association (2023331). This work made use of data 
supplied by the UK Swift Science Data Center at the University of Leicester.

\software{
\texttt{SciPy} \citep{Virtanen:2020NaMet..17..261V},
\texttt{Matplotlib} \citep{Hunter:2007CSE.....9...90H},
\texttt{heapy} \citep{heapy},
\texttt{BaySpec} \citep{bayspec},
\texttt{emcee} \citep{Foreman-Mackey:2013PASP..125..306F},
\texttt{corner} \citep{Foreman-Mackey:2016JOSS....1...24F},
\texttt{gbm\_drm\_gen} \citep{Burgess:2018MNRAS.476.1427B,Berlato:2019ApJ...873...60B},
\texttt{NumPy} \citep{Harris:2020Natur.585..357H},
\texttt{dust\_extinction} \citep{Gordon:2024JOSS....9.7023G},
\texttt{Astropy} \citep{astropy2022ApJ...935..167A}
}
\bibliography{sample631}{}
\bibliographystyle{aasjournal}

\begin{deluxetable}{lccc}
\tablecaption{Pulse-resolved Spectral and Energetic Properties of GRB~110213A
\label{tab1}}
\tablewidth{0pt}
\tablehead{
\colhead{Parameter} &
\colhead{Pulse I} &
\colhead{Pulse II} &
\colhead{Prior}
}
\startdata
$\alpha$
& $-1.34^{+0.21}_{-0.18}$
& $-1.08^{+0.15}_{-0.14}$
& $\mathcal{U}(-2,2)$ \\
$\beta$
& $-4.43^{+1.26}_{-1.07}$
& $-2.17^{+0.06}_{-0.09}$
& $\mathcal{U}(-6,-2)$ \\
$\log_{10}(E_{\rm p}/{\rm keV})$
& $1.93^{+0.11}_{-0.08}$
& $1.74^{+0.06}_{-0.05}$
& $\mathcal{U}(0,4)$ \\
$\log_{10}(A/A_0)$
& $-2.18^{+0.17}_{-0.15}$
& $-1.40^{+0.15}_{-0.14}$
& $\mathcal{U}(-10,10)$ \\
$S_{\gamma}$ $(10^{-6}\ {\rm erg\ cm^{-2}})$
& $1.46^{+0.21}_{-0.16}$
& $10.45^{+0.66}_{-0.65}$
& --- \\
$E_{\gamma,\rm iso}$ $(10^{52}\ {\rm erg})$
& $0.83^{+0.12}_{-0.09}$
& $5.96^{+0.38}_{-0.37}$
& --- \\
\enddata
\tablecomments{
$A$ is the normalization of the Band function at a pivot energy
of 100 keV, and
$A_0=1\ {\rm ph\ cm^{-2}\ s^{-1}\ keV^{-1}}$.
$\mathcal{U}(a,b)$ denotes a uniform distribution between $a$ and $b$.
The same priors were used for both pulses.
All quoted errors represent $1\sigma$ uncertainties.
}
\end{deluxetable}

\begin{deluxetable*}{l*{5}{c}}
\tablecaption{Best-fit Broken Power-law Parameters for the Optical and X-ray Light Curves
\label{tab2}}
\tablehead{
\colhead{Component} &
\colhead{$F_0$} &
\colhead{$\alpha_1$} &
\colhead{$\alpha_2$} &
\colhead{$t_b$} &
\colhead{$\omega$} \\
\colhead{} &
\colhead{(mJy)} &
\colhead{} &
\colhead{} &
\colhead{(s)} &
\colhead{}
}
\startdata
$R$-band Bump~I  & $6.57 \pm 0.29$ & $-3.56 \pm 0.29$ & $0.75 \pm 0.01$ & $191 \pm 8$    & $0.86 \pm 0.11$ \\
$R$-band Bump~II & $2.25 \pm 0.03$ & $-0.75 \pm 0.05$ & $1.68 \pm 0.03$ & $5974 \pm 144$ & $2.00$ \\
X-ray           & $0.19 \pm 0.12$ & $-0.84 \pm 0.34$ & $2.00 \pm 0.08$ & $1974 \pm 429$ & $0.43 \pm 0.14$ \\
\enddata
\tablecomments{
The smoothness parameter for $R$-band Bump~II is fixed at $\omega=2$. 
All quoted errors represent $1\sigma$ uncertainties.
}
\end{deluxetable*}

\begin{deluxetable*}{lcccc}
\tabletypesize{\small}
\tablecaption{Prior Distributions and MCMC Constraints for the
Two-Jet Afterglow Model
\label{tab3}}
\tablewidth{0pt}
\tablehead{
\colhead{Parameter} &
\multicolumn{2}{c}{Prior} &
\multicolumn{2}{c}{Posterior median} \\
\colhead{} &
\colhead{Jet I} &
\colhead{Jet II} &
\colhead{Jet I} &
\colhead{Jet II}
}
\startdata
$\log E_{\rm K,iso}$ $({\rm erg})$
& $\mathcal{U}(52.5,55.0)$
& $\mathcal{U}(52.5,55.0)$
& $53.85^{+0.16}_{-0.04}$
& $53.18^{+0.03}_{-0.02}$ \\
$\log \Gamma_0$
& $\mathcal{U}(1.5,3.0)$
& $\mathcal{U}(1.0,2.5)$
& $2.04^{+0.02}_{-0.01}$
& $1.71^{+0.01}_{-0.01}$ \\
$\log \theta_j$ $({\rm rad})$
& $\mathcal{U}(-2.0,-0.5)$
& $\mathcal{U}(-2.0,-0.5)$
& $-2.00^{+0.01}_{-0.00}$
& $-1.48^{+0.02}_{-0.02}$ \\
$p$
& $\mathcal{U}(2.0,3.0)$
& $\mathcal{U}(2.0,3.0)$
& $2.17^{+0.09}_{-0.07}$
& $2.23^{+0.02}_{-0.02}$ \\
$\log \epsilon_e$
& $\mathcal{U}(-4.0,-0.5)$
& $\mathcal{U}(-4.0,-0.5)$
& $-1.83^{+0.10}_{-0.09}$
& $-0.51^{+0.01}_{-0.01}$ \\
$\log \epsilon_B$
& $\mathcal{U}(-5.0,-0.5)$
& $\mathcal{U}(-5.0,-0.5)$
& $-2.62^{+0.07}_{-0.29}$
& $-2.90^{+0.06}_{-0.06}$ \\
\hline
$A_{V,\rm host}$ $({\rm mag})$
& \multicolumn{2}{c}{$\mathcal{U}(0.0,0.5)$}
& \multicolumn{2}{c}{$0.18^{+0.01}_{-0.01}$} \\
$\log n$ $({\rm cm^{-3}})$
& \multicolumn{2}{c}{$\mathcal{U}(-1.0,2.0)$}
& \multicolumn{2}{c}{$1.18^{+0.07}_{-0.07}$} \\
\enddata
\tablecomments{
The reported values are the medians of the marginal posterior
distributions, with $1\sigma$ uncertainties defined by the
16th and 84th percentiles.
}
\end{deluxetable*}
\tabletypesize{\small}

\end{document}